\documentclass[conference,a4paper]{IEEEtran}

\usepackage{cite}
\ifCLASSINFOpdf
   \usepackage[pdftex]{graphicx}
   \usepackage{subfig}
\else
\fi
\usepackage{amsmath}
\usepackage[hidelinks,colorlinks=true,linkcolor=blue,citecolor=blue,urlcolor=blue]{hyperref}
\usepackage{adjustbox}

\renewcommand{\baselinestretch}{0.975}
\let\OLDthebibliography\thebibliography
\renewcommand\thebibliography[1]{%
  \OLDthebibliography{#1}%
  \setlength{\itemsep}{0pt}%
  \setlength{\parskip}{0pt}%
  \footnotesize
}

\begin{document}

\title{CLW-HFL: Task-Decomposed Hierarchical Federated Learning for Privacy-Preserving Network Intrusion Detection}

\author{\IEEEauthorblockN{Sepehr Ahmadi}
\IEEEauthorblockA{Computer Engineering and \\Information Technology Department\\
Razi University\\
Kermanshah, Iran\\
\textit{sepehrahmadi.ce@gmail.com}}
\and
\IEEEauthorblockN{Mahmood Ahmadi}
\IEEEauthorblockA{Computer Engineering and \\Information Technology Department\\
Razi University\\
Kermanshah, Iran\\
\textit{m.ahmadi@razi.ac.ir}}}

\maketitle

\begin{abstract}
Accurate cyberattack classification is central to network security, yet centralized machine learning requires transmitting sensitive traffic logs to a single server, creating privacy and bandwidth risks. Federated Learning (FL) trains models locally, but hierarchical deployments introduce Non-IID heterogeneity, communication overhead, and convergence challenges that remain poorly understood. We implement and evaluate CLW-HFL, a four-layer hierarchical FL architecture whose core principle is \emph{task decomposition}: the nine attack categories of the UNSW-NB15 benchmark are split across three specialized federated layers, each trained on a non-overlapping subset, while existing privacy components are added as a complementary stage: Secure Aggregation at the router and gateway layers, and Distributed Differential Privacy, Paillier Partial Homomorphic Encryption, and FedAdam on the gateway layer's updates at the Cloud. We evaluate it with a task-partitioned emulation on UNSW-NB15, not on traffic captured at separate network layers. CLW-HFL achieves 0.76\,$\pm$\,0.017 accuracy with oracle routing (upper bound) and 0.70\,$\pm$\,0.014 with a learned MLP routing classifier (90.1\% routing accuracy), surpassing a flat FedAvg baseline (0.65) and matching a centralized baseline (0.70), while transmitting 23.5\% less model-parameter data per round than flat FedAvg (measured). Minority classes (\emph{Worms}, \emph{Analysis}) remain under-detected (F1\,$<$\,0.15). These results report accuracy and communication efficiency for hierarchical federated intrusion detection, and the Cloud-layer behavior under an existing privacy stack.
\end{abstract}

\IEEEpeerreviewmaketitle

\section{Introduction}
\label{sec:intro}

Modern networks face a growing volume of cyberattacks that signature-based detection struggles to keep up with \cite{wu2022ai,lavaur2022evolution}. Machine learning has produced stronger anomaly detectors, but the standard approach centralizes all training data on a single server \cite{mcmahan2016communication}, so in large distributed deployments nodes must send raw traffic logs off-site, raising privacy concerns and consuming significant bandwidth.

Federated Learning (FL) sidesteps data centralization by training locally and exchanging only model updates \cite{mcmahan2016communication,regan2022federated,friha2022felids}. The catch: real network deployments are far from ideal FL conditions—clients observe skewed, Non-IID traffic distributions, communication rounds are expensive, and multi-layer hierarchies introduce additional convergence and privacy challenges \cite{li2020federated,sattler2019robust}.

We propose CLW-HFL,\footnote{Code available at: \url{https://github.com/SepehrAhmady/CLW-HFL}} a four-layer hierarchical FL system that addresses these challenges through \emph{taxonomy-based task decomposition}. Rather than asking a single global model to distinguish all ten classes (nine attack types and Normal) simultaneously on class-imbalanced data, CLW-HFL assigns each attack category to a network layer using a fixed, taxonomy-based rule, for example exploit and fuzzing patterns to edge nodes, reconnaissance and denial-of-service patterns to intermediate routers, and backdoor traffic to gateway devices. The mapping is a design choice based on how these attack types are usually described, not something we observed in traffic captured at different network positions (Section~III and Limitations). This assignment---which has received limited attention in prior HFL-based IDS work---reduces per-layer task complexity, helps alleviate local class imbalance, and enables a lightweight learned routing classifier to achieve 90.1\% routing accuracy using only raw network features at inference time, without ground-truth attack labels. Existing privacy components are then added as a complementary stage: Secure Aggregation at the router and gateway layers, and Distributed DP, Paillier encryption, and FedAdam on the gateway layer's updates at the Cloud. These are established techniques that we combine rather than propose; they play a complementary role, and the contribution of this paper is the task decomposition.

The central question this paper addresses is: \emph{how can hierarchical federated architectures balance privacy protection, communication efficiency, and detection accuracy in realistic, imbalanced network environments?} The main contributions are:
\begin{itemize}
 \item Task decomposition for hierarchical FL intrusion detection, the central contribution: CLW-HFL is a four-layer architecture in which each layer specializes in a non-overlapping attack subset assigned by a taxonomy-based rule.
 \item A complementary privacy stage that combines existing components---pairwise-masking Secure Aggregation (Layers B and C), Distributed DP with RDP accounting (Layer C), Paillier PHE \cite{paillier1999public}, and FedAdam at the Cloud. We do not claim novelty for these mechanisms; we report their communication cost and Cloud-layer behavior when used together with task decomposition.
 \item Empirical evaluation on UNSW-NB15 (10 classes, task-partitioned emulation) showing CLW-HFL outperforms flat FedAvg and matches the centralized baseline with a learned MLP router (90.1\% routing accuracy), while transmitting 23.5\% less model-parameter data per round than flat FedAvg; persistent minority-class failures are characterized and attributed to data scarcity.
\end{itemize}

\section{Related Work}
\label{sec:related}
\subsection{Federated Learning Foundations}
McMahan et al.\ \cite{mcmahan2016communication} introduced Federated Learning to train models collaboratively without centralizing data. In each round, selected clients train locally and return updates, which the server averages weighted by sample count (FedAvg). Hierarchical FL (HFL) inserts intermediate aggregation servers between clients and the cloud to reduce central communication load and improve scalability \cite{bouzinis2021wireless,liu2020clientedgecloud}. These designs leave two problems open. FedAvg degrades under Non-IID data because local updates drift toward each client's class mix; FedProx \cite{li2020federated} limits the drift with a proximal term, but both train a single model that must separate every class. Generic HFL keeps the same task at every tier, so each model's class imbalance remains; our HFL w/o TD baseline (Table~\ref{perf-table}) shows the hierarchy alone brings no accuracy gain.

\subsection{Privacy-Preserving Mechanisms in FL}
Keeping data local does not fully protect privacy: gradient inversion attacks can reconstruct training samples from shared updates \cite{zhu2019deep,geiping2020inverting}. Three defenses are typically combined: \emph{Secure Aggregation} \cite{li2022secure,bonawitz2016practical}, where the server sums updates without seeing individual ones; \emph{Differential Privacy (DP)} \cite{abadi2016deep}, which adds calibrated Gaussian noise for an $(\varepsilon,\delta)$ guarantee; and \emph{Homomorphic Encryption (HE)} \cite{ebel2025orion}, which computes on ciphertexts (Hijazi et al.\ \cite{hijazi2024secure} use it with FL in IoT). These defenses have costs: DP noise lowers accuracy \cite{abadi2016deep} and encryption inflates message size \cite{ebel2025orion,hijazi2024secure}. They also do not change what a model has to learn, so the Non-IID and imbalance problems remain. We use them as existing components and report their communication cost and Cloud-layer behavior under task decomposition (Section~\ref{sec:eval}).

\subsection{FL-Based IDS: Prior Results and Limitations}
Friha et al.\ \cite{friha2022felids} proposed FELIDS for agricultural IoT using binary classification on NSL-KDD, reporting 95--99\% accuracy. FELIDS is a flat design on a binary task, so it does not address multi-class imbalance or hierarchical deployment; CLW-HFL targets a 10-class task on UNSW-NB15 with a hierarchical structure. Other FL-IDS works achieve similar results but typically use binary tasks on outdated benchmarks, or flat (non-hierarchical) FL that does not scale to large heterogeneous deployments \cite{li2020federated}.

Belenguer et al.\ \cite{belenguer2025review} and Zhang et al.\ \cite{zhang2025survey} review FL-IDS work published through 2025 and identify hierarchical aggregation and Non-IID heterogeneity as the main open challenges, which are the problems CLW-HFL targets. Althunayyan et al.\ \cite{althunayyan2024hierarchical} propose hierarchical FL for in-vehicle intrusion detection with layer-specialized aggregation, but without a cryptographic privacy layer and in a different domain. CLW-HFL differs mainly in assigning attack categories to layers (task decomposition), and it adds existing privacy mechanisms as a complementary stage; both are evaluated on the full multi-class UNSW-NB15 benchmark.

In short, flat methods do not reduce per-model task complexity, generic HFL does not specialize its tiers, and privacy mechanisms do not address heterogeneity. CLW-HFL tackles the first two through task decomposition and treats the third as a complementary stage.

\section{System Architecture}
\label{sec:arch}

\subsection{Problem Formulation}
\begin{figure}[t]
\centering
\includegraphics[width=3.1in]{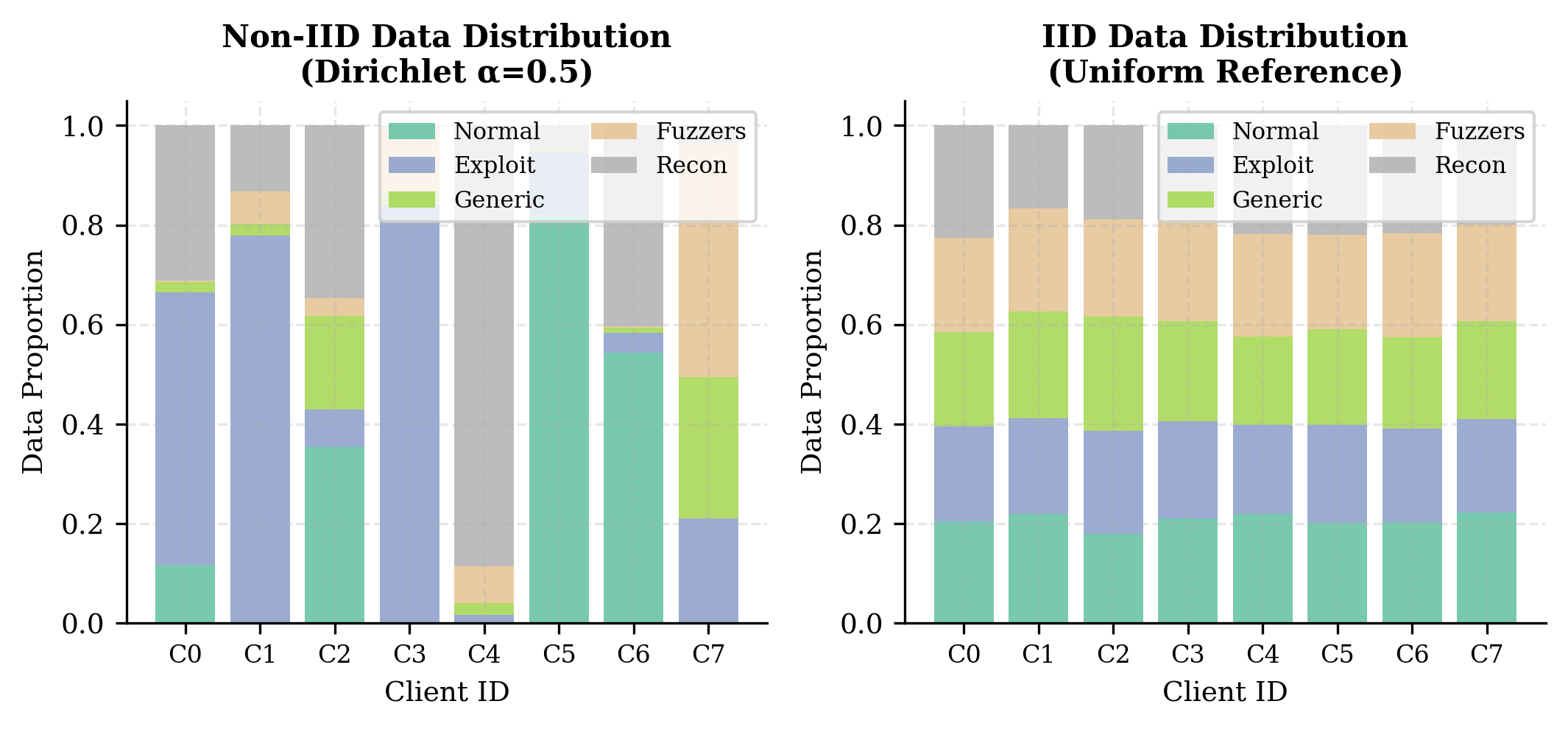}
\caption{Simulated Non-IID client data distribution using Dirichlet partitioning ($\alpha=0.5$) compared against a near-uniform IID reference.}
\label{fig_noniid}
\end{figure}

We consider $K$ distributed client nodes, each with a local dataset $\mathcal{D}_k$ of size $n_k$. The global objective is:
\begin{equation}\label{global-obj}
\min_{w} F(w) = \sum_{k=1}^{K} p_k F_k(w), \qquad p_k = \frac{n_k}{n}.
\end{equation}
In practice, client distributions are Non-IID and class-imbalanced: normal traffic vastly outnumbers attack traffic, causing standard FedAvg to suffer from client drift. Training data is partitioned using a Dirichlet distribution with concentration $\alpha$ to simulate this (Figure~\ref{fig_noniid}, eight clients shown).

\subsection{The CLW-HFL Architecture}
CLW-HFL organizes four layers: Layer A (Edge) $\rightarrow$ Layer B $\rightarrow$ Layer C $\rightarrow$ Cloud.

\textbf{Deployment Emulation Note.} The current evaluation is a task-partitioned emulation, not a measurement on a real three-layer network. All layers train on the same UNSW-NB15 feature space (194 features); the only difference between the layers' data is which attack classes (plus Normal) each one receives, and clients are simulated by Dirichlet partitioning. No traffic was collected or replayed separately at edge, router, or gateway positions. The layer names therefore describe the intended deployment, not what was measured.

\textbf{Taxonomy-Based Task Decomposition.} The nine UNSW-NB15 attack categories are distributed across layers by a taxonomy-based design choice: each category is mapped to the layer where its typical behavior would, in principle, be easiest to see. This mapping is an assumption of the design, not an empirical finding:
\begin{itemize}
  \item Layer A: \emph{Exploits, Shellcode, Fuzzers, Generic, Normal} (5-class)
  \item Layer B: \emph{Reconnaissance, DoS, Worms, Analysis, Normal} (5-class)
  \item Layer C: \emph{Backdoor, Normal} (binary)
\end{itemize}
Edge nodes (Layer A) are assumed to observe raw application-layer payloads, where exploit injection, shellcode delivery, and fuzzing appear as anomalous packet content. Intermediate routers (Layer B) emulate aggregation of flows across multiple hosts, where scan patterns (Reconnaissance), volumetric floods (DoS), and cross-host propagation (Worms, Analysis) are usually described as easier to spot in traffic aggregates than at single endpoints. Gateway devices (Layer C) monitor all ingress/egress for a network segment, which is the usual argument for placing Backdoor detection there. UNSW-NB15 was captured at a single point, so it cannot confirm these visibility arguments; the records are only partitioned by label. Each attack category belongs to exactly one layer; \emph{Normal} traffic appears in all three as the negative class.

This partitioning reduces per-layer task complexity and local class imbalance, since each layer trains a 5- or 2-class classifier rather than a single 10-class model on heavily skewed data. Backbone weights are not transferred between layers: each layer sees a different label distribution, so independent initialization lets its feature extractor specialize.

\begin{figure*}[t]
\centering
\includegraphics[width=6.3in]{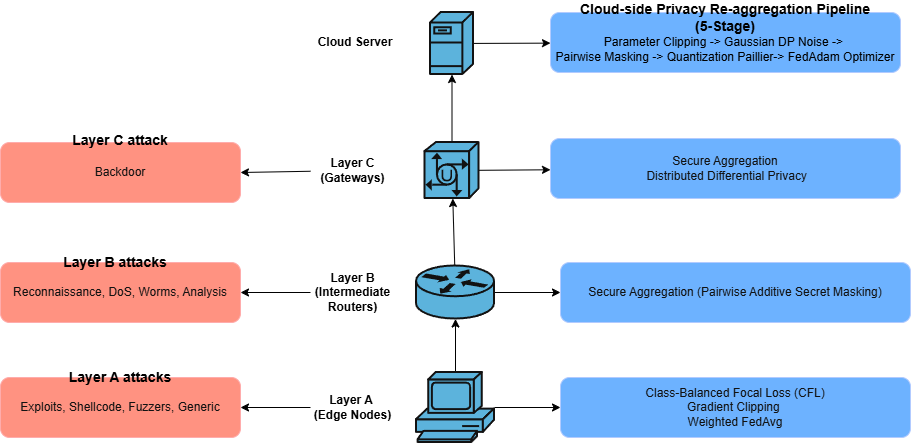}
\caption{CLW-HFL four-layer hierarchical federated learning architecture for network intrusion detection.}
\label{fig_arch}
\end{figure*}

\textbf{Shared Model: MultiHeadIDSMLP.} All layers use the same backbone: a feature-wise attention gate (Linear(194$\rightarrow$97)$\rightarrow$ReLU$\rightarrow$Linear(97$\rightarrow$194)$\rightarrow$Sigmoid) followed by two residual blocks (194$\rightarrow$128$\rightarrow$64), with three independent linear heads (\texttt{head\_binary}, \texttt{head\_category}, \texttt{head\_fine}). Each layer initializes and uses only its own head, and only the backbone plus active head are transmitted per client per round.

\textbf{Layer A (Edge Nodes).} 30 clients train a 5-class \texttt{head\_binary} with \emph{Class-Balanced Focal Loss} \cite{lin2017focal,cui2019class}:
\begin{equation}\label{focal}
\mathcal{L}(p_t) = -w_c\,(1-p_t)^{\gamma}\log(p_t),
\end{equation}
where $w_c \propto (1-\beta^{n_c})^{-1}$ ($\beta=0.9999$) and $\gamma=2.0$. Gradient clipping bounds update norms:
\begin{equation}\label{clip}
g \leftarrow g \cdot \min\!\left(1, \frac{C}{\lVert g \rVert_2}\right),
\end{equation}
with $C=10.0$ also serving as the $\ell_2$ sensitivity bound for Cloud-level DP. Aggregation uses weighted FedAvg; cryptographic operations are avoided at this layer to conserve edge resources.

\textbf{Layer B (Intermediate Routers).} 10 clients train a 5-class \texttt{head\_category} over (Reconnaissance, DoS, Worms, Analysis, Normal). The backbone is initialized independently, without any weights from Layer A. Aggregation uses pairwise-masking Secure Aggregation.

\textbf{Layer C (Gateways).} 10 clients train a binary \texttt{head\_binary} for Backdoor vs.\ Normal. Aggregation uses Secure Aggregation and Distributed DP, and per-round client updates are forwarded to the Cloud for cryptographic re-aggregation.

\textbf{Cloud (Global Server).} The Cloud applies a five-stage pipeline to Layer C's updates. \emph{(1) DP Sensitivity Clipping}: each client delta is clipped to $\ell_2$ norm $C=10.0$. \emph{(2) Distributed Gaussian DP Noise}: each client adds $\mathcal{N}(0,\sigma^2/n_{\text{clients}})$ locally, so the aggregate noise has $\sigma = \text{noise\_multiplier} \times C$, preserving the Gaussian mechanism's $(\varepsilon,\delta)$-DP guarantee without server-side noise. \emph{(3) Pairwise Additive Secret Masking} \cite{bonawitz2016practical}: client pairs derive shared masks via HMAC-SHA256 that cancel in the sum, so the server never sees individual plaintext updates. \emph{(4) Quantization and Paillier Encryption} \cite{ebel2025orion}: values are clamped to $[-15.0,15.0]$, quantized to 16-bit fixed-point, and encrypted under a 2048-bit Paillier key; the server sums ciphertexts homomorphically and decrypts only the aggregate. \emph{(5) FedAdam Update} \cite{reddi2021adaptive}:
\begin{equation}\label{fedadam}
w^{(t+1)} = w^{(t)} + \eta_s \cdot \frac{m_t}{\sqrt{v_t} + \tau},
\end{equation}
with $\eta_s=0.1$, $\beta_1=0.9$, $\beta_2=0.99$, $\tau=0.001$. Privacy cost is tracked cumulatively using an RDP accountant \cite{mironov2017renyi}, converted to $(\varepsilon,\delta)$-DP each round.

\subsection{Evaluation Protocol}
We evaluate on \textbf{UNSW-NB15} \cite{zoghi2021unsw}, which provides nine distinct attack categories plus Normal traffic (10 classes total) and pronounced class imbalance. We use UNSW-NB15 rather than IoT datasets such as TON-IoT \cite{toniot2021} because per-layer subsets need enough samples per class for Dirichlet partitioning across up to 30 clients, and its attack categories map onto CLW-HFL's edge--router--gateway taxonomy.

We compare five configurations: a \emph{Centralized} baseline (single 10-class model, 60 epochs, full data access), a \emph{Flat FedAvg} baseline (50 clients, all 10 classes, plain two-tier FedAvg, 15 rounds), \emph{FedProx} \cite{li2020federated}, identical to Flat FedAvg (flat, 50 clients directly connected to one server with full participation, 15 rounds, 2 local epochs, batch size 128, SGD with learning rate 0.01, momentum 0.9, weight decay $10^{-4}$, same Dirichlet partition and class-balanced focal loss) except for the added proximal term, with $\mu=0.1$ chosen by validation macro-F1 from $\{0.001, 0.01, 0.1, 1.0\}$, a hierarchical variant without task decomposition (\emph{HFL w/o TD}) in which all three tiers (30/10/10 clients) train on all 10 classes with 2, 2, and 1 edge rounds per cloud round over 15 cloud rounds and no privacy stack, and \emph{CLW-HFL}. All federated methods use a Dirichlet partition with $\alpha=0.5$. All baselines were re-implemented and run under identical conditions (same split, preprocessing, and seeds 13, 42, 2024), and we report mean $\pm$ std of Accuracy, Recall, and F1 (Macro and Weighted). Communication per round is $2\sum_{k=1}^{K} S_{\text{model}}$ with $S_{\text{model}}$ the active-head-only payload per client.

\textbf{Unified Global Evaluation.} No single CLW-HFL head covers all 10 classes, so global accuracy is computed under two routing strategies. \emph{Oracle routing} directs each test sample to the correct layer using its true label, providing an upper bound. \emph{Learned routing} uses a lightweight MLP classifier (two hidden layers: 64 and 32 units) trained to predict layer assignment (A, B, or C) from raw network features. Routing labels are derived from ground-truth attack labels offline during training; at inference the router sees only raw feature vectors and only decides which layer handles each sample. This routing classifier achieves 90.1\,$\pm$\,0.2\% layer-assignment accuracy.  Both strategies are reported in Table~\ref{perf-table}.

\section{Performance Evaluation}
\label{sec:eval}

\subsection{Overall Performance Comparison}
We primarily evaluate the deployable learned-routing configuration (MLP Routing), while oracle routing is reported only as an upper-bound reference.

Table~\ref{perf-table} summarizes results on UNSW-NB15. CLW-HFL achieves 0.76\,$\pm$\,0.017 accuracy with oracle routing (upper bound) and 0.70\,$\pm$\,0.014 with a learned MLP routing classifier---both results over 3 seeds. The MLP router achieves 90.1\,$\pm$\,0.2\% routing accuracy, suggesting that layer assignment is learnable from raw features. Note that with MLP routing, CLW-HFL accuracy (0.70\,$\pm$\,0.014) is comparable to the centralized baseline (0.70\,$\pm$\,0.007) with 23.5\% lower model-parameter communication volume than flat FedAvg. The hierarchy alone does not explain the gain over flat FedAvg (0.65): HFL w/o TD reaches 0.645 and FedProx 0.638, so the improvement is tied to task decomposition, where each layer solves a 5- or 2-class problem on data relevant to its own traffic subset. The gain under learned routing is not uniform across metrics, though: its macro recall (0.44) is below that of FedAvg, FedProx, and HFL w/o TD (0.47--0.48).

The oracle--MLP gap is larger for F1-Macro (0.58 vs.\ 0.39) than for accuracy (0.76 vs.\ 0.70). The largest per-class losses are on Backdoor and DoS (Section~\ref{sec:eval}.B): a mis-routed sample reaches a layer that never saw its class, which collapses that class's F1, and F1-Macro weights all classes equally.

Two caveats apply: (i) the fixed layer assignment follows the attack taxonomy and is not validated against real per-layer traffic (see Limitations); (ii) per-class scores (Section~\ref{sec:eval}.B) show minority classes remain severely under-detected.

\begin{table*}[t]
\centering
\renewcommand{\arraystretch}{1.25}
\caption{Performance Comparison on UNSW-NB15}
\label{perf-table}
\footnotesize
\begin{tabular}{|c||c|c|c|c|c|c|}
\hline
\textbf{Metric} & \textbf{Centralized} & \textbf{FedAvg} & \textbf{FedProx} & \textbf{HFL w/o TD} & \textbf{\shortstack{CLW-HFL Oracle$^{\dagger}$\\(upper bound)}} & \textbf{\shortstack{CLW-HFL MLP$^{\ddagger}$\\(learned routing)}}\\
\hline
Accuracy          & 0.70\,$\pm$\,0.007 & 0.65\,$\pm$\,0.008 & 0.638\,$\pm$\,0.0111 & 0.645\,$\pm$\,0.0107 & 0.76\,$\pm$\,0.017 & 0.70\,$\pm$\,0.014 \\
F1 (Weighted)     & 0.74\,$\pm$\,0.007 & 0.69\,$\pm$\,0.008 & 0.69\,$\pm$\,0.009 & 0.69\,$\pm$\,0.003 & 0.79\,$\pm$\,0.014 & 0.73\,$\pm$\,0.011 \\
F1 (Macro)        & 0.42\,$\pm$\,0.005 & 0.33\,$\pm$\,0.025 & 0.33\,$\pm$\,0.022 & 0.32\,$\pm$\,0.016 & 0.58\,$\pm$\,0.014 & 0.39\,$\pm$\,0.007 \\
Recall (Weighted) & 0.70\,$\pm$\,0.007 & 0.65\,$\pm$\,0.008 & 0.638\,$\pm$\,0.0111 & 0.645\,$\pm$\,0.0107 & 0.76\,$\pm$\,0.017 & 0.70\,$\pm$\,0.014 \\
Recall (Macro)    & 0.56\,$\pm$\,0.008 & 0.47\,$\pm$\,0.006 & 0.48\,$\pm$\,0.005 & 0.48\,$\pm$\,0.011 & 0.70\,$\pm$\,0.018 & 0.44\,$\pm$\,0.011 \\
\hline
\end{tabular}
\\[3pt]
\begin{minipage}{0.97\textwidth}
\raggedright
All results: mean\,$\pm$\,std over 3 seeds (13, 42, 2024); std is the population std (ddof\,=\,0). $^{\dagger}$Oracle routing uses true labels to pick the layer; it is an upper bound, not a deployable result. $^{\ddagger}$MLP routing classifier (90.1\%\,$\pm$\,0.2\% routing acc.). FedProx: $\mu=0.1$ (validation macro-F1); its and HFL w/o TD's Accuracy and weighted Recall are shown to three decimals because both round to 0.64. HFL w/o TD: all 10 classes on all three tiers, no SecAgg/DP/PHE. Federated methods: Dirichlet $\alpha=0.5$.
\end{minipage}
\end{table*}

\begin{figure}[t]
\centering
\includegraphics[width=3.1in]{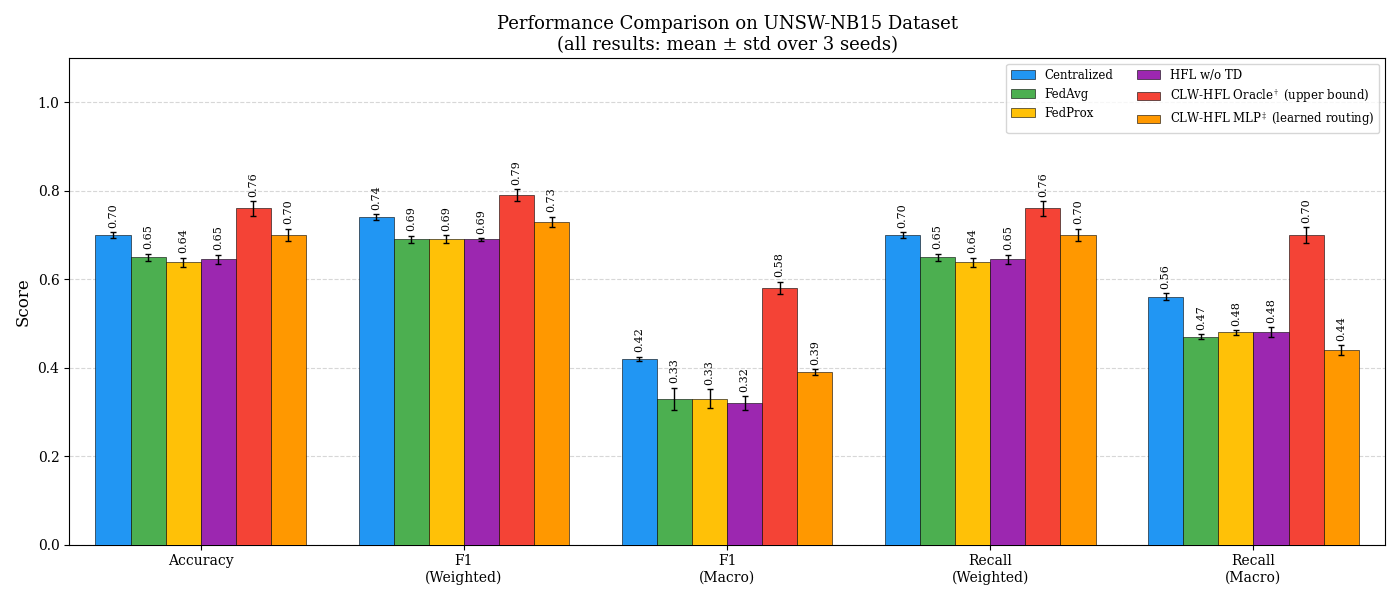}
\caption{Performance across five metrics for all six configurations (mean $\pm$ std over 3 seeds). CLW-HFL Oracle uses oracle routing and is an upper bound; CLW-HFL MLP uses learned routing.}
\label{fig_perf}
\end{figure}

\subsection{Per-Class Detection Performance}
\begin{figure}[t]
\centering
\includegraphics[width=3.1in]{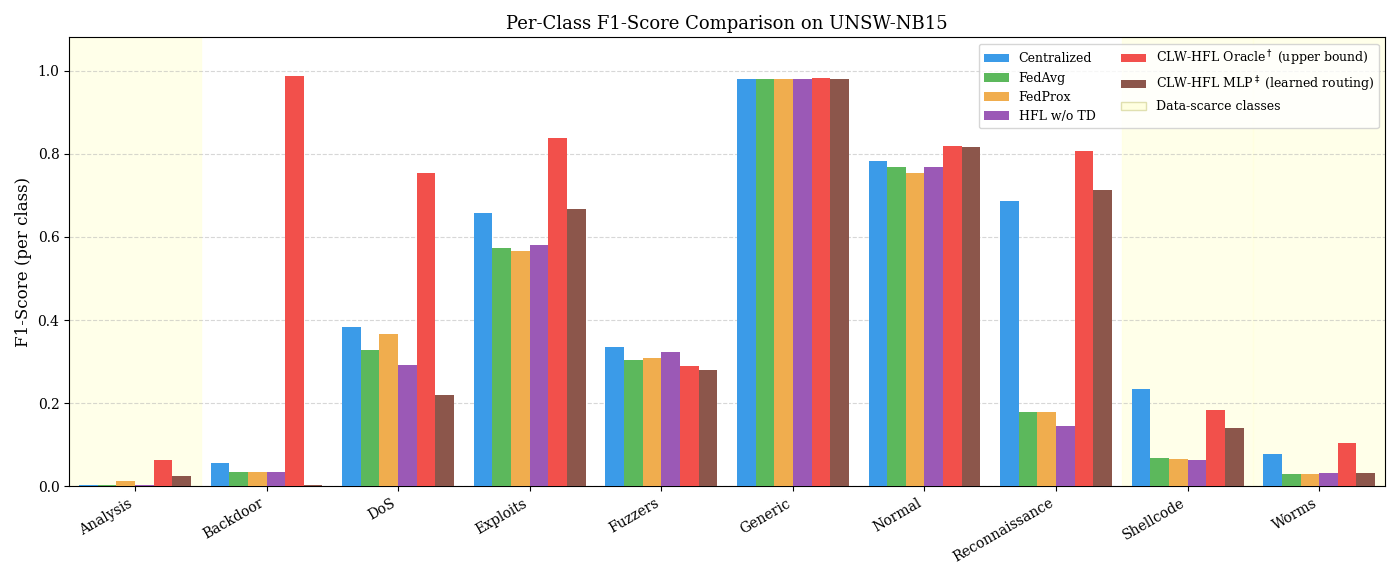}
\caption{Per-class F1 for all six configurations. CLW-HFL is shown with oracle routing (upper bound) and with learned MLP routing. Minority classes (\emph{Analysis}, \emph{Worms}, \emph{Shellcode}) suffer the most severe degradation.}
\label{fig_perclass}
\end{figure}

Figure~\ref{fig_perclass} breaks down F1 by attack category for all six configurations. Minority-class failures are \emph{not} specific to CLW-HFL: the centralized model scores F1\,=\,0.003 on Analysis and 0.079 on Worms, flat FedAvg 0.004 and 0.031, and the other federated baselines are equally low. These reflect data scarcity in UNSW-NB15 itself (Worms has only 44 test samples).

With oracle routing (upper bound), CLW-HFL gives the highest F1 on Analysis (0.064 vs.\ 0.003 centralized), Worms (0.104 vs.\ 0.079), Backdoor (0.987 vs.\ 0.055), Exploits (0.837), and Reconnaissance (0.806). On Fuzzers and Shellcode the centralized model scores higher (0.234 vs.\ 0.183 on Shellcode).

With the MLP router, Backdoor F1 falls to near zero and DoS to about 0.22, below all four baselines (0.29--0.38), while Reconnaissance (about 0.71) and Exploits (about 0.67) stay at or above the centralized model. This is consistent with rare classes being sent to a layer that never saw them, so the gains on Backdoor and DoS depend on routing quality.

\subsection{Convergence Behavior}
\begin{figure}[t]
\centering
\includegraphics[width=3.1in]{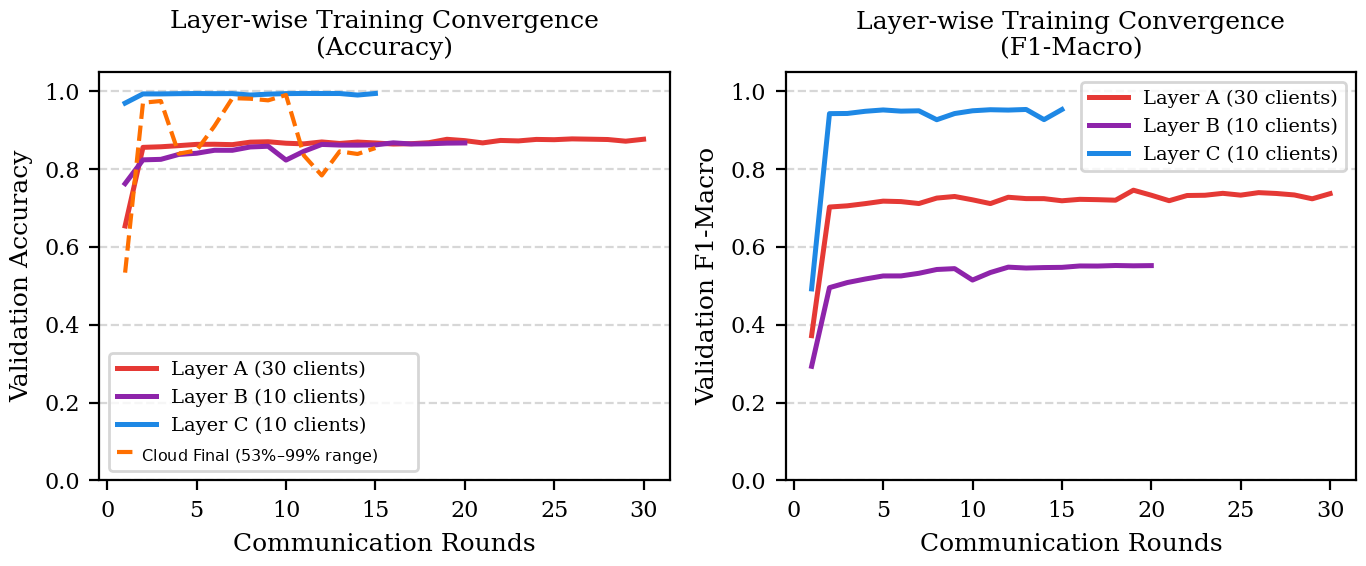}
\caption{Layer-wise training convergence (accuracy and F1-Macro) across communication rounds for Layers A, B, and C.}
\label{fig_conv}
\end{figure}

Figure~\ref{fig_conv} shows layer-wise convergence. Layer A stabilizes within 10--15 rounds on its five-class task; Layer B converges more slowly due to rare classes (Worms, Analysis); Layer C converges fastest, as binary Backdoor vs.\ Normal is the most tractable task.

\subsection{Communication Overhead and Scalability}
\begin{figure}[t]
\centering
\includegraphics[width=3.1in]{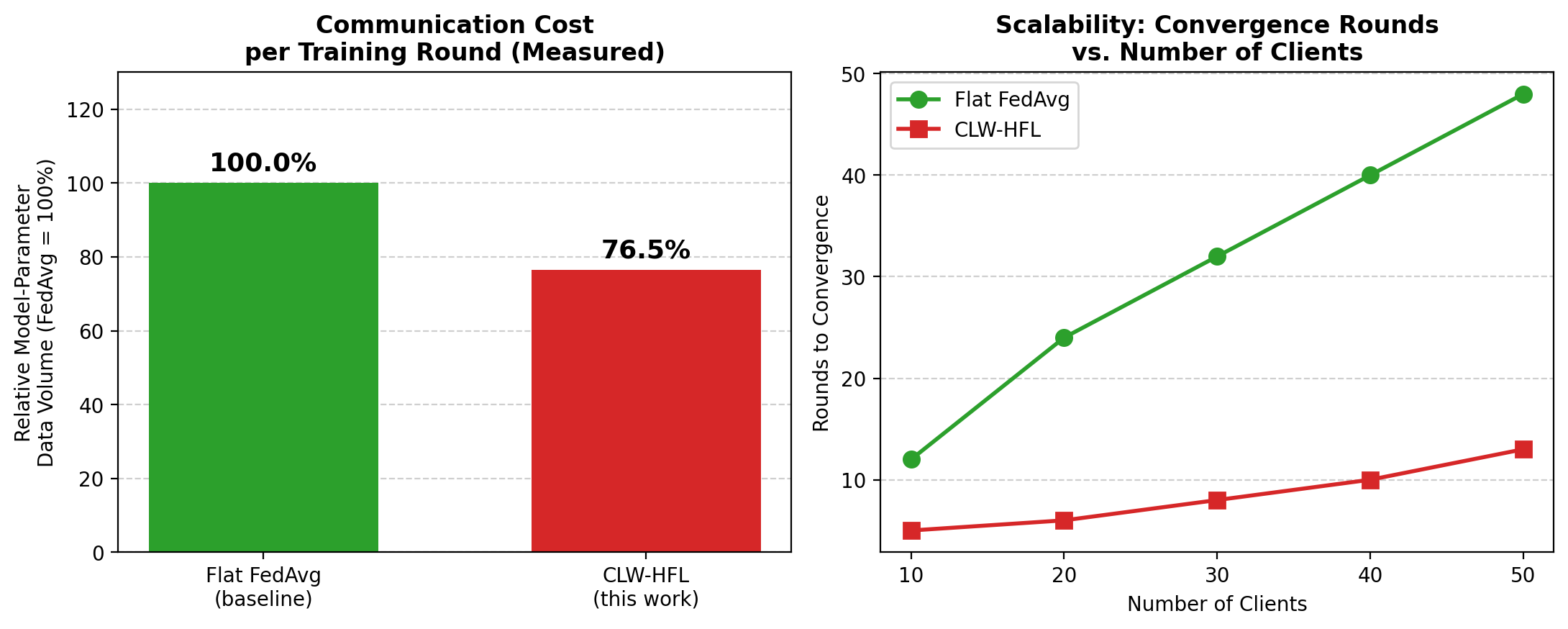}
\caption{Left: measured model-parameter message volume per training round, normalized to flat FedAvg (100\%). CLW-HFL transmits 76.5\% of flat FedAvg's volume, including the Paillier PHE overhead ($2.67\times$ at the Cloud layer). Right: convergence rounds vs.\ number of clients, comparing flat FedAvg and CLW-HFL.}
\label{fig_overhead}
\end{figure}

Figure~\ref{fig_overhead} shows measured communication volume per training round. CLW-HFL transmits 38.8\,MB per round across all four layers (Layer A: 15.2\,MB, Layer B: 5.1\,MB, Layer C: 5.1\,MB, Cloud encrypted: 13.4\,MB), vs.\ 50.8\,MB for flat FedAvg---a 23.5\% reduction, from hierarchical aggregation and active-head-only payloads. The Paillier PHE pipeline increases the Cloud payload by 2.67$\times$ relative to plaintext; without PHE the total would be about 30.4\,MB, 40\% below flat FedAvg. The architecture also scales more favorably with client population: convergence rounds grow sub-linearly for CLW-HFL as client count increases, whereas flat FedAvg grows roughly linearly.

\subsection{Privacy Stack Behavior}
\begin{figure}[t]
\centering
\includegraphics[width=3.1in]{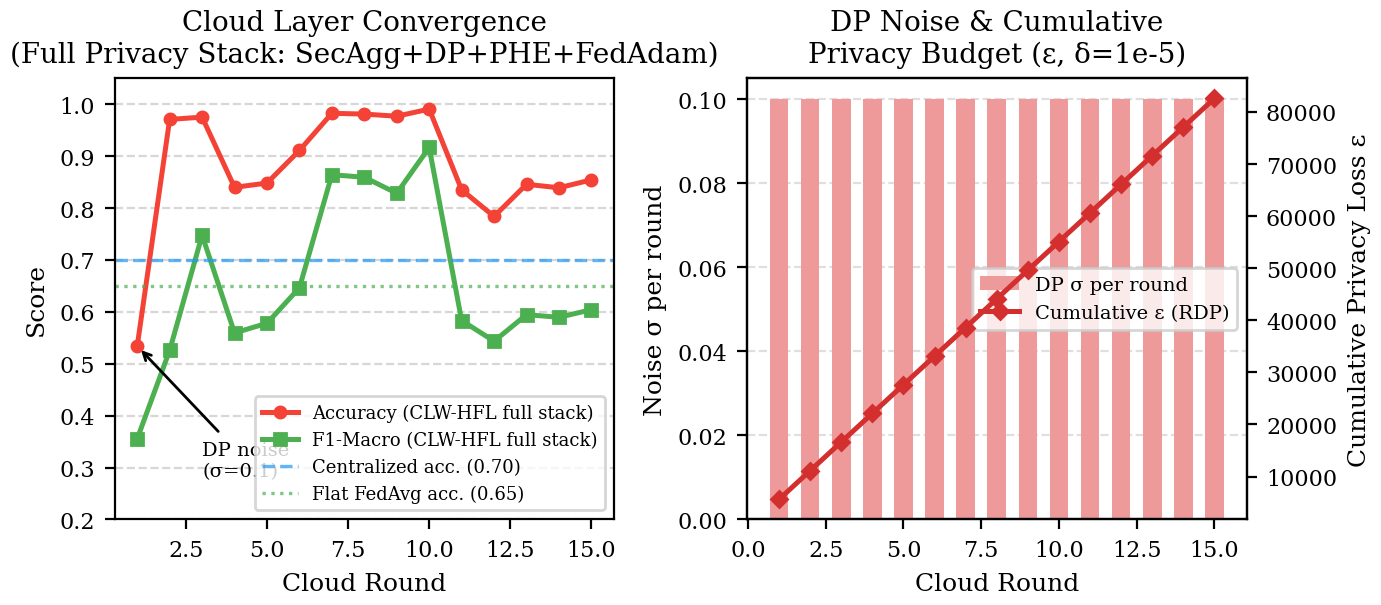}
\caption{Left: Cloud-layer accuracy and F1-Macro (Layer C's binary task) per round under the full privacy stack; the dashed reference lines are 10-class accuracies of the centralized (0.70) and flat FedAvg (0.65) models and are not directly comparable. Right: DP noise multiplier $\sigma$ per round and cumulative privacy budget $\varepsilon$ ($\delta=10^{-5}$) across Cloud rounds.}
\label{fig_ablation}
\end{figure}

Figure~\ref{fig_ablation} shows Cloud-layer behavior under the full privacy stack (Secure Aggregation, Distributed DP, Paillier PHE, and FedAdam) on Layer C's binary task. Accuracy and F1-Macro rise quickly after the first round but then oscillate instead of converging smoothly, unlike Layer C's local training in Figure~\ref{fig_conv}: over rounds 2--15, accuracy ranges roughly between 0.78 and 0.99 and F1-Macro between 0.53 and 0.92. We did not ablate the individual mechanisms, so we cannot attribute this behavior to any one of them. The noise multiplier is fixed at 0.1, and the cumulative $\varepsilon$ (Figure~\ref{fig_ablation}, right) reaches about $8\times10^{4}$ after 15 rounds ($\delta=10^{-5}$), so in this configuration the DP component gives no meaningful formal privacy guarantee; we report it to show behavior, not as a privacy claim. The communication cost of Paillier PHE is given in Section~IV-D.

\subsection{Limitations}
The assignment of attack categories to Layers A, B, and C is a taxonomy-based design choice, not an empirical observation of network visibility. We did not capture traffic at edge, router, and gateway positions, and UNSW-NB15 comes from a single capture, so our data cannot show that, for example, Reconnaissance is easier to see at a router than at an endpoint. The evaluation is a task-partitioned emulation (Section~III-B): the layers are label-based partitions of the same feature space. The results support the claim that such a partition helps learning, not that it reflects what real devices observe. We also did not compare against random or alternative assignments, so we cannot say how much of the gain depends on this mapping. Layer A uses only gradient clipping and plain weighted FedAvg, so edge updates have no cryptographic protection, and DP is applied only on the gateway layer's updates; we therefore make no end-to-end privacy claim, and we did not ablate the individual privacy mechanisms, so their separate effect on accuracy is unmeasured. All federated methods were run with a single Dirichlet concentration ($\alpha=0.5$), so we cannot say how the comparison changes under milder or stronger heterogeneity. Evaluation on traces collected at separate network positions is needed to test the visibility assumption directly.

\section{Conclusion}
\label{sec:conc}

This paper suggests that \emph{taxonomy-based task decomposition}---assigning attack categories to federated layers by design, based on assumed rather than measured visibility---is a practically effective strategy for hierarchical intrusion detection on UNSW-NB15. With a lightweight routing pre-classifier (90.1\% layer-assignment accuracy from raw features), CLW-HFL \emph{matches centralized accuracy} (0.70\,$\pm$\,0.014 vs.\ 0.70\,$\pm$\,0.007) while transmitting 23.5\% less model-parameter data than flat FedAvg and, through existing mechanisms added as a complementary stage (Secure Aggregation at the router and gateway layers; Distributed Differential Privacy, Paillier PHE, and FedAdam on the gateway layer's updates at the Cloud), privacy protection above the edge layer---a practical pathway toward scalable, privacy-preserving IDS deployments in heterogeneous enterprise networks.

Minority attack classes (Analysis, Worms, Shellcode) score low F1 across all evaluated systems because of data scarcity in UNSW-NB15, and F1 on Backdoor and DoS depends on routing quality. Future work includes federated data augmentation, layer-local oversampling, and evaluation on real per-layer traces.


\begin{thebibliography}{00}

\bibitem{wu2022ai} Y. Wu, J. Ge, and T. Li, \emph{AI and Machine Learning for Network and Security Management}, 1st ed. Wiley, 2022.

\bibitem{lavaur2022evolution} L. Lavaur, M.-O. Pahl, Y. Busnel, and F. Autrel, ``The evolution of federated learning-based intrusion detection and mitigation: A survey,'' \emph{IEEE Trans. Network Service Manage.}, vol. 19, no. 3, pp. 2309--2332, Sept. 2022.

\bibitem{mcmahan2016communication} H. B. McMahan, E. Moore, D. Ramage, S. Hampson, and B. A. y Arcas, ``Communication-efficient learning of deep networks from decentralized data,'' \emph{arXiv preprint arXiv:1602.05629}, 2016.

\bibitem{regan2022federated} C. Regan, M. Nasajpour, R. M. Parizi, S. Pouriyeh, A. Dehghantanha, and K.-K. R. Choo, ``Federated IoT attack detection using decentralized edge data,'' \emph{Machine Learning with Applications}, vol. 8, p. 100263, 2022.

\bibitem{friha2022felids} O. Friha, M. A. Ferrag, L. Shu, L. Maglaras, K.-K. R. Choo, and M. Nafaa, ``FELIDS: Federated learning-based intrusion detection system for agricultural Internet of Things,'' \emph{Journal of Parallel and Distributed Computing}, vol. 165, pp. 17--31, 2022.

\bibitem{li2020federated} T. Li, A. K. Sahu, M. Zaheer, M. Sanjabi, A. Talwalkar, and V. Smith, ``Federated optimization in heterogeneous networks,'' \emph{arXiv preprint arXiv:1812.06127}, 2020.

\bibitem{sattler2019robust} F. Sattler, S. Wiedemann, K.-R. M\"uller, and W. Samek, ``Robust and communication-efficient federated learning from Non-IID data,'' \emph{arXiv preprint arXiv:1903.02891}, 2019.







\bibitem{bouzinis2021wireless} P. S. Bouzinis, P. D. Diamantoulakis, and G. K. Karagiannidis, ``Wireless federated learning (WFL) for 6G networks---Part I: Research challenges and future trends,'' \emph{arXiv preprint arXiv:2105.00842}, 2021.

\bibitem{liu2020clientedgecloud} L. Liu, J. Zhang, S. H. Song, and K. B. Letaief, ``Client-edge-cloud hierarchical federated learning,'' in \emph{Proc. IEEE ICC}, 2020, pp. 1--6.

\bibitem{zhu2019deep} L. Zhu, Z. Liu, and S. Han, ``Deep leakage from gradients,'' \emph{arXiv preprint arXiv:1906.08935}, 2019.

\bibitem{geiping2020inverting} J. Geiping, H. Bauermeister, H. Dr\"oge, and M. Moeller, ``Inverting gradients---how easy is it to break privacy in federated learning?'' \emph{arXiv preprint arXiv:2003.14053}, 2020.

\bibitem{li2022secure} K. H. Li, P. P. B. de Gusm\~ao, D. J. Beutel, and N. D. Lane, ``Secure aggregation for federated learning in Flower,'' \emph{arXiv preprint arXiv:2205.06117}, 2022.

\bibitem{bonawitz2016practical} K. Bonawitz et al., ``Practical secure aggregation for federated learning on user-held data,'' \emph{arXiv preprint arXiv:1611.04482}, 2016.

\bibitem{abadi2016deep} M. Abadi et al., ``Deep learning with differential privacy,'' in \emph{Proc. ACM SIGSAC Conf. Computer and Communications Security}, 2016, pp. 308--318.

\bibitem{ebel2025orion} A. Ebel, K. Garimella, and B. Reagen, ``Orion: A fully homomorphic encryption framework for deep learning,'' \emph{arXiv preprint arXiv:2311.03470}, 2023.

\bibitem{lin2017focal} T.-Y. Lin, P. Goyal, R. Girshick, K. He, and P. Doll\'ar, ``Focal loss for dense object detection,'' \emph{arXiv preprint arXiv:1708.02002}, 2017.

\bibitem{cui2019class} Y. Cui, M. Jia, T.-Y. Lin, Y. Song, and S. Belongie, ``Class-balanced loss based on effective number of samples,'' in \emph{Proc. IEEE CVPR}, 2019, pp. 9268--9277.

\bibitem{reddi2021adaptive} S. J. Reddi et al., ``Adaptive federated optimization,'' in \emph{Proc. ICLR}, 2021.

\bibitem{mironov2017renyi} I. Mironov, ``R\'enyi differential privacy of the Gaussian mechanism,'' in \emph{Proc. IEEE CSF}, 2017, pp. 263--275.

\bibitem{zoghi2021unsw} Z. Zoghi and G. Serpen, ``UNSW-NB15 computer security dataset: Analysis through visualization,'' \emph{arXiv preprint arXiv:2101.05067}, 2021.

\bibitem{paillier1999public} P. Paillier, ``Public-key cryptosystems based on composite degree residuosity classes,'' in \emph{Proc. EUROCRYPT}, 1999, pp. 223--238.

\bibitem{toniot2021} N. Moustafa, ``A new distributed architecture for evaluating AI-based security systems at the edge: Network TON\_IoT datasets,'' \emph{Sustainable Cities and Society}, vol. 72, p. 102994, 2021.

\bibitem{belenguer2025review} A. Belenguer, J. A. Pascual, and J. Navaridas, ``A review of federated learning applications in intrusion detection systems,'' \emph{Computer Networks}, vol. 258, p. 111023, Feb. 2025.

\bibitem{zhang2025survey} H. Zhang et al., ``Survey of federated learning in intrusion detection,'' \emph{Journal of Parallel and Distributed Computing}, vol. 196, p. 104999, 2025.

\bibitem{althunayyan2024hierarchical} M. Althunayyan, A. Javed, O. Rana, and T. Spyridopoulos, ``Hierarchical federated learning-based intrusion detection for in-vehicle networks,'' \emph{Future Internet}, vol. 16, no. 12, p. 451, 2024.

\bibitem{hijazi2024secure} N. M. Hijazi, M. Aloqaily, M. Guizani, B. Ouni, and F. Karray, ``Secure federated learning with fully homomorphic encryption for IoT communications,'' \emph{IEEE Internet of Things Journal}, vol. 11, no. 3, pp. 4289--4300, 2024.

\end{thebibliography}
\end{document}